\documentclass[trackchanges,twocolumn]{aastex701}
\usepackage{booktabs}
\usepackage{xcolor}

\newcommand{\frbb}{FRB~20210912A}
\newcommand{\frba}{FRB~20181112A}
\newcommand{\host}{HG20210912A}
\begin{document}

\title{A Fast Radio Burst Associated to a 29th Magnitude Host Galaxy by JWST: Implications for FRB Progenitors}

\author[orcid=0000-0001-9434-3837,sname='Deller',gname='Adam']{Adam~T.~Deller}
\affiliation{Centre for Astrophysics and Supercomputing, Swinburne University of Technology, Post Office Box 218, Hawthorn, VIC 3122, Australia}
\affiliation{ARC Centre of Excellence for Gravitational Wave Discovery (OzGrav), Hawthorn, VIC 3122, Australia}
\email[show]{adeller@swin.edu.au}  

\author[orcid=0000-0003-2804-0648,sname='Nanayakkara',gname='Themiya']{Themiya~Nanayakkara}
\affiliation{Centre for Astrophysics and Supercomputing, Swinburne University of Technology, Post Office Box 218, Hawthorn, VIC 3122, Australia}
\affiliation{Sydney Institute for Astronomy, School of Physics, The University of Sydney, Camperdown, NSW 2006, Australia}
\email[]{}

\author[orcid=0000-0002-5025-4645,sname='Gordon',gname='Alexa']{Alexa~C.~Gordon}
\altaffiliation{Brinson Prize Fellow}
\affiliation{Center for Interdisciplinary Exploration and Research in Astrophysics (CIERA) and Department of Physics and Astronomy, Northwestern University, Evanston, IL 60208, USA}
\affiliation{Cahill Center for Astronomy and Astrophysics, MC 249-17, California Institute of Technology, Pasadena, CA 91125, USA}
\email[]{}

\author[orcid=0000-0002-6437-6176,sname='James',gname='Clancy']{Clancy~W.~James}
\affiliation{International Centre for Radio Astronomy Research, Curtin University, Bentley, 6102, WA, Australia}
\email[]{}

\author[orcid=0009-0007-5296-4046,sname='Kahinga',gname='Lordrick']{Lordrick~A.~Kahinga}
\affiliation{Department of Astronomy and Astrophysics, University of California, Santa Cruz, CA 95064, USA}
\affiliation{Department of Physics, University of Dodoma, College of Natural and Mathematical Sciences, 1 Benjamin Mkapa Road, Iyumbu 41218, Dodoma, Tanzania}
\email[]{}

\author[orcid=0000-0003-4032-2445,sname='Kawinwanichakij',gname='Lalitwadee']{Lalitwadee~Kawinwanichakij} 
\affiliation{Centre for Astrophysics and Supercomputing, Swinburne University of Technology, Post Office Box 218, Hawthorn, VIC 3122, Australia}
\email[]{}

\author[orcid=0000-0002-8987-1544,sname='Jaini',gname='Akhil']{Akhil Jaini}
\affiliation{Centre for Astrophysics and Supercomputing, Swinburne University of Technology, Post Office Box 218, Hawthorn, VIC 3122, Australia}
\email[]{}

\author[orcid=0000-0002-3254-9044,sname='Glazebrook',gname='Karl']{Karl~Glazebrook}
\affiliation{Centre for Astrophysics and Supercomputing, Swinburne University of Technology, Post Office Box 218, Hawthorn, VIC 3122, Australia}
\email[]{}

\author[orcid=0000-0003-2149-0363,sname='Bannister',gname='Keith']{Keith~W.~Bannister}
\affiliation{Australia Telescope National Facility, CSIRO Space \& Astronomy, Box 76 Epping, NSW 1710, Australia}
\affiliation{Sydney Institute for Astronomy, School of Physics, The University of Sydney, Camperdown, NSW 2006, Australia}
\email[]{}

\author[orcid=0000-0002-2864-4110,sname='Bera',gname='Apurba']{Apurba~Bera}
\affiliation{ASTRON, the Netherlands Institute for Radio Astronomy, Oude Hoogeveensedijk 4, 7991 PD Dwingeloo, The Netherlands}
\affiliation{International Centre for Radio Astronomy Research, Curtin University, Bentley, 6102, WA, Australia}
\email[]{}

\author[orcid=0000-0002-7738-6875,sname='Prochaska',gname='J. Xavier']{J.~Xavier~Prochaska}
\affiliation{Department of Astronomy and Astrophysics, University of California, Santa Cruz, CA 95064, USA}
\affiliation{Kavli Institute for the Physics and Mathematics of the Universe (Kavli IPMU), 5-1-5 Kashiwanoha, Kashiwa, 277-8583, Japan}
\email[]{}

\author[orcid=0000-0002-7285-6348,sname='Shannon',gname='Ryan']{Ryan~M.~Shannon}
\affiliation{Centre for Astrophysics and Supercomputing, Swinburne University of Technology, Post Office Box 218, Hawthorn, VIC 3122, Australia}
\affiliation{ARC Centre of Excellence for Gravitational Wave Discovery (OzGrav), Hawthorn, VIC 3122, Australia}
\email[]{}

\author[orcid=0000-0002-7374-935X,sname='Fong',gname='Wen-fai']{Wen-fai Fong}
\affiliation{Center for Interdisciplinary Exploration and Research in Astrophysics (CIERA) and Department of Physics and Astronomy, Northwestern University, Evanston, IL 60208, USA}
\email[]{}

\author[orcid=0000-0002-5067-8894,sname='Glowacki',gname='Marcin']{Marcin~Glowacki}
\affiliation{Institute for Astronomy, University of Edinburgh, Royal Observatory, Blackford Hill, Edinburgh EH9 3HJ, UK}
\affiliation{Inter-University Institute for Data Intensive Astronomy, Department of Astronomy, University of Cape Town, Cape Town, South Africa}
\affiliation{International Centre for Radio Astronomy Research, Curtin University, Bentley, 6102, WA, Australia}
\email[]{}

\author[orcid=0009-0001-6463-3080,sname='Hoffmann',gname='Jordan']{Jordan~L.~Hoffmann}
\affiliation{International Centre for Radio Astronomy Research, Curtin University, Bentley, 6102, WA, Australia}
\email[]{}

\author[orcid=0000-0003-1483-0147,sname='Marnoch',gname='Lachlan']{Lachlan~Marnoch}
\affiliation{School of Mathematical and Physical Sciences, Macquarie University, NSW 2109, Australia}
\affiliation{Astrophysics and Space Technologies Research Centre, Macquarie University, Sydney, NSW 2109, Australia}
\affiliation{Australia Telescope National Facility, CSIRO Space \& Astronomy, Box 76 Epping, NSW 1710, Australia}
%\affiliation{The ARC Centre of Excellence for All-Sky Astrophysics in 3 Dimensions (ASTRO 3D)}
\email[]{}

\author[orcid=0000-0003-4501-8100,sname='Ryder',gname='Stuart']{Stuart~D.~Ryder}
\affiliation{School of Mathematical and Physical Sciences, Macquarie University, NSW 2109, Australia}
\affiliation{Astrophysics and Space Technologies Research Centre, Macquarie University, Sydney, NSW 2109, Australia}
\email[]{}

\author[orcid=0000-0002-1883-4252,sname='Tejos',gname='Nicolas']
{Nicolas Tejos}
\affiliation{Instituto de F\'isica, Pontificia Universidad Cat\'olica de Valpara\'iso, Casilla 4059, Valpara\'iso, Chile}
\email[]{}

\author[orcid=0000-0003-0203-1196,sname='Wang',gname='Yuanming']{Yuanming~Wang}
\affiliation{Centre for Astrophysics and Supercomputing, Swinburne University of Technology, Post Office Box 218, Hawthorn, VIC 3122, Australia}
\email[]{}

\begin{abstract}

Detected by the Australian Square Kilometre Array Pathfinder in 2021, FRB 20210912A is a fast radio burst whose dispersion measure of 1234 pc cm$^{-3}$ places its host galaxy at a redshift of $z \lesssim 1.8$. 
Its temporal-polarimetric features are both strikingly similar to those of an otherwise unrelated source (FRB 20181112A) and compatible with widely applied models for neutron star emission, which gave rise to a prediction (based on the known redshift of FRB 20181112A) that FRB~20210912A should have originated at a redshift of $z\sim1.33$, well within the plausible range allowed by the burst dispersion measure.
However, despite a precise localization and very deep optical/near-infrared follow-up (R$>$26.7 mag, K$>$24.9 mag), no host could be identified from ground-based imaging. In this paper, we present JWST/NIRCam imaging that reveals an extremely faint (29th magnitude) galaxy coincident with its location, which is confidently associated as the FRB host. 
In deep JWST/NIRSpec spectroscopy of this host galaxy, no significant ($>$3$\sigma$) features are visible, and the host's spectroscopic redshift remains unconfirmed.
Within the plausible redshift range given the properties of the FRB and host ($z=1.41_{-0.25}^{+0.21}$), however, it must be an extremely low luminosity dwarf galaxy (lower than any other known host of a non-repeating FRB), and we discuss implications for the FRB host population.

\end{abstract}

%\keywords{\uat{Galaxies}{573} --- \uat{Cosmology}{343} --- \uat{High Energy astrophysics}{739} --- \uat{Interstellar medium}{847} --- \uat{Stellar astronomy}{1583} --- \uat{Solar physics}{1476}}


\section{Introduction} 

Fast radio bursts (FRBs) are intense, millisecond-duration radio pulses \citep{lorimer_bright_2007}. They exhibit a frequency-dependent signal delay imprinted by  passage through ionized material that provides a direct measurement of the integrated electron column density along the source sight-line, quantified by the dispersion measure, DM. Since FRBs are powerful enough to be detected over cosmological distances \citep{121102Host,bannister_single_2019}, redshift measurement of the host galaxies enables the mapping of the (otherwise invisible) ionized cosmic web, via the calculation of average line-of-sight electron density for an ensemble of FRBs. The ``Macquart" relation between DM and redshift reveals previously ``missing" baryons \citep{Macquart20} and can not only resolve the Universe's large-scale structure \citep[e.g.][]{Lee2022}, but also place unique and complementary constraints on the Hubble constant $H_0$ and other cosmological parameters \citep{Zhao2020,James22}. To date, two FRB host galaxies at $z>1$ have been securely identified via multiple emission lines  \citep{Ryder23,Caleb26} and another based on a single emission line \citep{Connor+25}, although several more FRBs are very likely at $z>1$ based on their extremely high DMs \citep[e.g.][]{CHIME_Cat2}.

Studies of FRB host galaxies also relate to their extreme yet elusive progenitor(s). The host size, star-formation rate, and offset distribution of FRBs are most similar to that of core-collapse supernovae \citep{Bhandari+22}, and FRB host galaxies tend to follow the star-forming main sequence \citep{2023ApJ...954...80G}.  \citet{DSA_Sharma_sfr} have suggested that there is a deficit of low-luminosity FRB hosts, whereas \citet{Loudas25} finds no discrepancy. \citet{ClancyPATH} find an excess of low-luminosity hosts when using the deep, magnitude-limited sample of host galaxies detected by the Australian Square Kilometre Array Pathfinder, ASKAP \citep{2025PASA...42...36S}, which includes extremely low-luminosity objects such as the host of FRB 20230708A \citep{Muller26}. Certainly, the significant fraction of FRBs originating from dwarf host galaxies \citep{bhandari_nonrepeating_2023,2024ApJ...977L...4H} suggests that observational biases due to optical survey incompleteness may be skewing the known FRB host galaxy distribution --- a problem which is made worse when studying distant ($z \gtrsim 1$) FRBs, where a dwarf host will likely be undetectable to current ground-based optical instruments.

Magnetars with millisecond spin periods have long been hypothesized as the FRB progenitor due to their extremely large energy reservoir \citep{Metzger2017magnetar} --- however, the only direct evidence for this hypothesis comes from a Galactic magnetar producing lower-luminosity bursts \citep{2020Natur.587...59B,chimefrb_collaboration_bright_2020}. Indirect evidence comes from associations between particularly active repeating FRBs and persistent radio sources (PRSs), suggestive of an extremely bright pulsar wind nebula or supernova remnant \citep{121102Host,Niu2022}; the $\mu$s variability timescale of FRBs with low scattering timescales \citep{2018MNRAS.478.1209F,Cho2020, 2021ApJ...919L...6M}, requiring a compact progenitor; and the intense magneto-ionic environments \citep{michilli_extreme_2018} and (likely consequentially) rapid polarization variability \citep{luo_diverse_2020} found in many FRBs. Yet, despite thousands of bursts being detected, no FRB has yet shown periodic behavior similar to that of pulsars, and only one has shown a polarization position angle (PA) swing characteristic of emission from a rotating dipole \citep{2025Natur.637...43M}, as per the rotating vector model \citep{rad69rvm}.

Discovered in 2021 by ASKAP \citep{Marnoch2023}, the properties of \frbb\ make it particularly relevant to both progenitor and host studies. Its large DM of 1234 pc cm$^{-3}$ immediately suggests a high redshift origin, as its high Galactic latitude of $-$70$^{\circ}$ suggests a near-negligible contribution of $\sim$20 pc cm$^{-3}$ from the Milky Way ISM. A simple application of the Macquart relation assuming a host environment typical of that seen for other FRBs then predicts a redshift of $z\approx1.2 \pm 0.2$. \frbb\ has not been seen to emit any repeat radio bursts, despite 326\,hr of exposure in the ASKAP observations reported by \citet{2025PASA...42...36S}. Very deep ground-based optical and near infrared (NIR) observations at the site of \frbb\ failed to uncover a host galaxy, requiring that the host be amongst the faintest known \citep[R$>$26.7 and K$>$24.9 at 5$\sigma$;][]{Marnoch2023}. This unseen host is doubly crucial --- its redshift is predicted to provide one of the highest leverage points on the DM-$z$ relation, but also it may potentially be the faintest FRB host galaxy. Only the recently published FRB 20240304B, with its host found by the James Webb Space Telescope (JWST)'s Near Infrared Camera to have $m_{\mathrm{F200W,AB}}= 27.83 \pm 0.06$ and $z=2.15$, is confirmed to probe this regime of such faint, high-redshift hosts \citep{Caleb26}.

\frbb\ also shows unique time-domain polarization properties. \citet{Bera24} show that the temporal variation of the linear polarization position angle across the two sub-bursts of \frbb\ resembles the characteristic PA swings observed in orthogonally rotating Galactic pulsars \citep[e.g.][]{johnston19mnras}. This indicates that the two sub-bursts are associated with opposite magnetic poles of a magnetized neutron star; the PA profile near the peaks of the sub-bursts is broadly consistent with the Rotating Vector Model \citep[RVM;][]{rad69rvm} for an inclination of $\sim$$100^{\circ}$ and a magnetic obliquity of $\sim$$124^{\circ}$. 
Furthermore, \frbb\ shows a near-identical time-profile to the burst \frba\ previously detected by ASKAP at redshift 0.4755 \citep{Prochaska+19} %\citep[][see the right panel of Figure~\ref{fig:twin}]{Cho2020} --- 
sharing its unique polarization properties --- but with a relative time-dilation factor of 0.633. Based on its striking temporal-polarimetric similarities to \frba, \citet{Bera24} hypothesize that these bursts are ``cosmic clocks" with a constant rest frame timescale, originating in near--maximally rotating neutron stars with rest frame spin periods of $\approx$ 1.1 ms, and predict a redshift of $1.330\pm0.015$ (1$\sigma$, statistical\footnote{A typographical error in \citet{Bera24} gave the predicted redshift as 1.35 instead of 1.33.}) for \frbb, which is consistent with expectations from the Macquart relation. If confirmed, the redshifts of FRBs of this class could be predicted independent of a host galaxy identification, enabling precision cosmological applications without requiring costly spectroscopic follow-up for distant sources.

This Letter reports the identification of the host galaxy of \frbb\ using JWST and the unsuccessful attempt to measure its spectroscopic redshift. \frbb\ is only the second likely $z>1$ FRB host to be observed with JWST, after FRB\,20240304B
\citep{Caleb26}.  We discuss the implications of these results for the broader FRB host galaxy population.

\section{Host galaxy identification and follow-up}
\label{sec:obs}

\subsection{Radio localization of \frbb}\label{localisation}

The original radio localization of \frbb\ reported in \citet{Marnoch2023} was RA$=23^{\rm h}23^{\rm m}10\fs35$, Dec$=-30^{\circ}24'19\farcs2$
(J2000), with an estimated 68\% confidence interval of 0\farcs4 in R.A. and 0\farcs3 in Dec. Since this publication, the absolute astrometry of the radio sources in the Rapid ASKAP Continuum Survey \citep[RACS;][]{2020PASA...37...48M} has been better characterized and improved \citep{Jaini25,Jaini26} by modeling and removing spatially dependent systematic offsets. The revised RACS positions are now used in the latest version of the CELEBI pipeline used for offline analysis of ASKAP FRBs \citep{Glowacki26}. Using these improved capabilities\footnote{For \frbb, we use RACS-Mid1 as the reference catalog, which is optimal because it is both closer in radio frequency to the FRB than the RACS-Low1 catalog used initially, and has lower residual systematic errors.}, the updated radio localization of \frbb\ is RA$=23^{\rm h}23^{\rm m}10\fs420$, Dec$=-30^{\circ}24'19\farcs65$ (J2000), where the $1\sigma$ uncertainty ellipse (including the RACS-Mid1 astrometric correction uncertainties of \citealt{Jaini26}) has semi-major and semi-minor axes of 0\farcs31 and 0\farcs30 and a position angle of $66^{\circ}$. 

Given the importance of the localization accuracy, we also obtained 30 minutes of phase-referenced 1--2 GHz observations of the five brightest continuum radio sources in the FRB 20210912A field with Director's Discretionary Time on the Karl G.\ Jansky Very Large Array (project code 25B-372, PI A.~T.~Deller), to allow a cross-check against their RACS positions. The mean correction derived using these VLA positions is consistent to within 1$\sigma$ with those derived from RACS-Mid1 positions.

\subsection{JWST imaging}
\label{sec:imaging}

JWST/NIRCam imaging of the \frbb\ field was obtained on 2024 October 15 as part of GO-5743 (PI: A.~T.~Deller), using simultaneous F200W and F322W2 observations with total on-source exposure times of 4984\,s per filter. The filters were selected to provide deep rest-frame optical/near-infrared continuum coverage over the redshift range implied by the FRB dispersion measure, following previous non-detections with 5$\sigma$ upper limits of $R_{\rm AB}=26.7$ and $K_{\rm s,AB}=24.9$. These data were designed both to identify a faint host candidate and to provide the astrometric reference needed for subsequent NIRSpec slit placement.

\begin{figure*}
\centering
  \includegraphics[width=500pt]{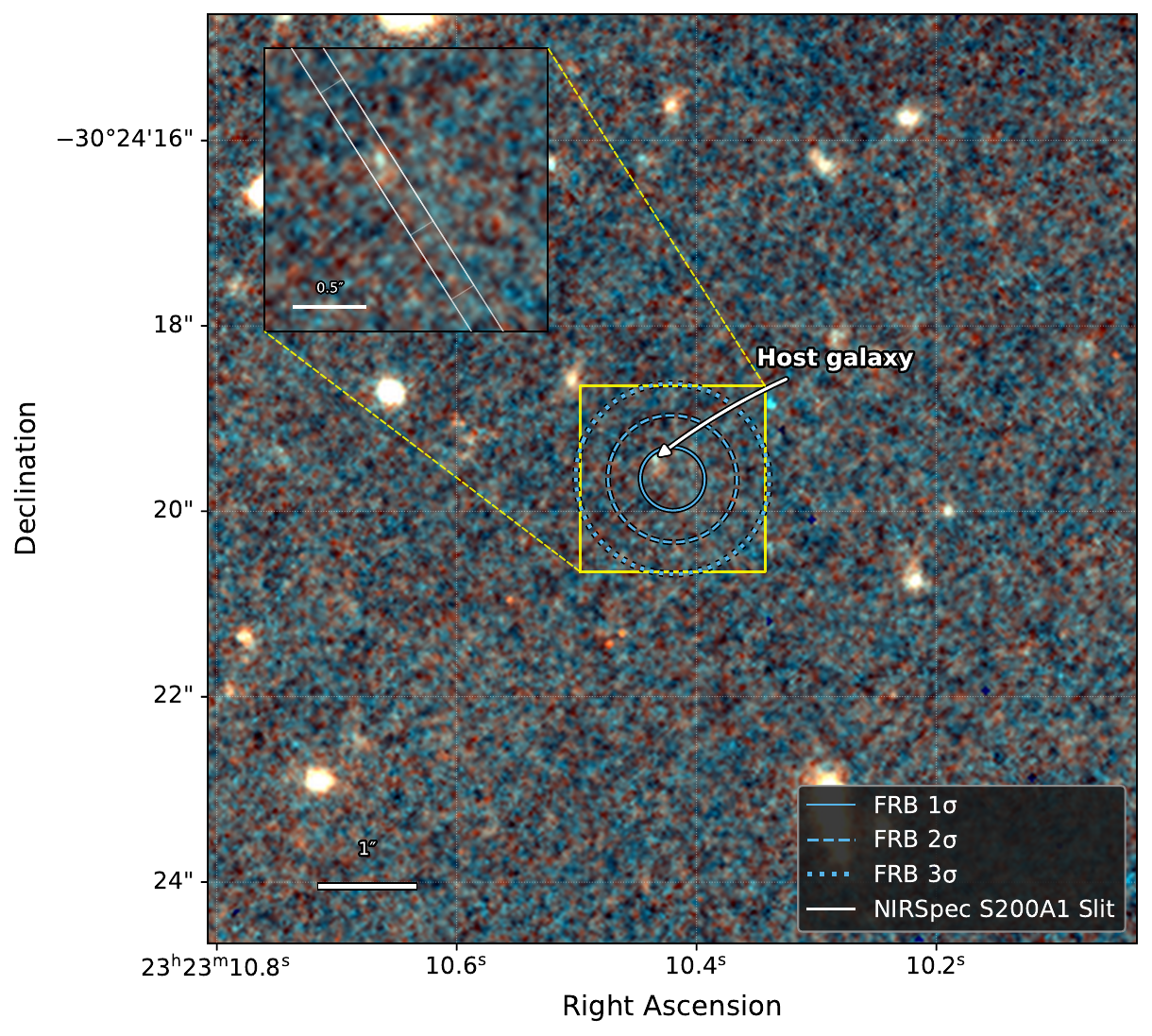}
  \caption{RGB image of the \frbb\ field, with the F200W filter shown as blue and the F322W2 filter as red. The sole galaxy within the FRB localization region (1, 2, and 3 $\sigma$ shown by the solid, dashed, and dotted blue lines, respectively) is shown in the zoomed inset. The NIRSpec S200A1 slit is overlaid on the inset.}
  \label{fig:nircam_image}
\end{figure*}

The data were reduced from the uncalibrated exposures using the JWST Calibration Pipeline \texttt{v2.0.0} with CRDS context \texttt{jwst\_1535.pmap}.  After standard detector- and image-level calibrations, including correlated $1/f$-noise removal and template-based wisp correction for the affected short-wavelength detectors, the exposures were astrometrically aligned with \texttt{tweakreg} and drizzled to a common $0\farcs0312$ pixel grid defined by the F200W mosaic, yielding pixel-aligned F200W and F322W2 mosaics. The mosaics were not tied to an external reference catalog; a comparison with \textit{Gaia} DR3 stars (with proper motions propagated to the epoch of observation) shows a coherent offset of $(\Delta\alpha\cos\delta,\Delta\delta)=(-0\farcs004,+0\farcs022)$ in F200W and $(-0\farcs007,+0\farcs025)$ in F322W2, with a star-to-star scatter of $\approx0\farcs01$. The absolute astrometric uncertainty of the NIRCam frame ($\lesssim0\farcs03$) is therefore an order of magnitude smaller than the FRB localization uncertainty. Figure \ref{fig:nircam_image} shows an RGB image created from the aligned mosaics.

To maximize sensitivity to a faint host, we constructed a summed F200W+F322W2 detection image from the aligned mosaics. Source detection was performed on this image using \texttt{photutils} segmentation with a signal-to-noise ratio (S/N) threshold of 1.5 and a minimum area of three connected pixels. A single source is detected within the $1\sigma$ FRB localization ellipse, offset by $0\farcs28$ from the best-fit FRB position.

Forced aperture photometry was then measured on the individual F200W and F322W2 mosaics using the same segmentation map and \texttt{JWSTSourceCatalog}. We adopt the EE70 aperture fluxes, corrected to total flux using the CRDS point-source aperture corrections, and do not apply any correction for the (negligible) Milky Way extinction. Because our $1/f$-noise correction was run without a background model, it removed the sky level before ramp fitting, meaning that the pipeline error arrays omit the sky photon noise (and, as for any drizzled mosaic, the correlations between pixels). We therefore derive the photometric uncertainties empirically from the scatter of $\sim$4000 randomly placed blank-sky apertures (with the same EE70 apertures, background annuli, and aperture corrections) in the mosaics around the host. The host candidate has $m_{\rm F200W,AB}=29.60\pm0.40$ mag and $m_{\rm F322W2,AB}=29.16\pm0.25$ mag.

As an independent check, the imaging was also reduced with \texttt{grizli} \citep{Grizli}, with the astrometry tied to Pan-STARRS1. Sources were detected with \texttt{SEP} \citep{Barbary2016} on an inverse-variance-weighted F200W+F322W2 image constructed in common $f_\nu$ units, using a detection threshold of $1\sigma$, a minimum area of nine pixels, deblending, cleaning, and convolution filtering. The host is recovered in this independent reduction, $0\farcs25$ from the best-fit FRB position, and source positions agree with those from the pipeline reduction to within a few $\times0\farcs01$. The pipeline catalog provides only second-moment widths as a measure of source size, and these frequently underestimate the sizes of faint sources (in some cases placing them below the width of the point-spread function). We therefore use the \texttt{grizli}/SEP catalog, which provides curve-of-growth half-light radii (\texttt{FLUX\_RADIUS}), for the host association in Section~\ref{sec:path}.

\subsection{Host galaxy identification}
\label{sec:path}

We utilize the NIRCam imaging in the F200W band, along with the FRB localization
reported in Section~\ref{localisation} above, to perform a Probabilistic Association
of Transients to their Hosts (PATH) analysis \citep{Aggarwal21}. We use F200W rather
than F322W2 for the PATH analysis because robust galaxy number counts at these depths
are available for F200W from JWST PEARLS observations \citep{Windhorst_2023}, which are
required for the magnitude-based priors.
Candidate positions and angular sizes are taken from the \texttt{grizli}/SEP
source catalog of the JWST imaging, and the magnitudes are the F200W total
magnitudes from the JWST pipeline photometry.
\citet{Aggarwal21} adopt the second-moment semimajor axis $\sigma_{\rm maj}$ returned by
the source extraction as the angular size entering the offset prior. For these
candidates, however, $\sigma_{\rm maj}$ is visibly smaller than the extent of the
sources on inspection of the images, and we therefore adopt the
\texttt{FLUX\_RADIUS} measured by \texttt{grizli}/SEP for all candidates instead. We apply an exponential prior on the angular offset from the host center with scale
size of half of the angular size, and a prior on the true host being unseen, $P(U)$, of
5\%.
One source detected 1\farcs33 from the FRB position in the JWST pipeline catalog
is not a real source: it is a cosmic-ray residual in a single F200W exposure that was
only partially flagged by the pipeline, and it has no counterpart in the
\texttt{grizli}/SEP catalog.
The priors and posteriors for all seven candidates within 3\arcsec\ of the
localization are shown in Table~\ref{tab:path_candidates}.
We find the nominal host, \host, to have a posterior
probability of 98.7\% of being the true host, which is well above the commonly applied
threshold of 90\% for determining confident FRB host associations
(e.g., \citealt{Bhandari+22,2023ApJ...954...80G}). The posterior on the true host
being unseen in the image is 1.3\%, while the next most probable host has a posterior
probability of 0.0025\%.
The association is driven by the localization rather than by the assumed candidate
sizes. Because the localization uncertainty ($\sim0\farcs3$) greatly exceeds the
candidate sizes, the posteriors are insensitive to the latter: adopting
$\sigma_{\rm maj}$ for all seven candidates, or halving or doubling the
\texttt{FLUX\_RADIUS} values, changes $P(O|x)$ for \host\ by less than 0.01, whereas
inflating the localization uncertainty to $1\arcsec$ reduces it below 0.6.
The result is similarly insensitive to the other analysis choices: extending the candidate
search radius to $5\arcsec$ or $10\arcsec$, or retaining the spurious source, each leave
$P(O|x)\geq0.97$, and performing the association entirely with the positions and
second-moment sizes from the pipeline catalog changes $P(O|x)$ by less than 0.01.
The prior probability that the true host is undetected is difficult to estimate
at these depths, as it requires extrapolating the FRB host-galaxy luminosity function well
beyond the regime in which it has been measured, but we note that \host\ remains a
confident association ($P(O|x)>0.9$) for any $P(U)\lesssim0.25$.
We therefore conclude that our nominal host galaxy is indeed
the true host of \frbb.

\begin{table*}
\caption{PATH priors and posteriors for the 7 candidate hosts within $3\arcsec$ of the \frbb\ localization, ordered by $P(O_i|x)$. $\phi$ is the angular size (\texttt{FLUX\_RADIUS}) used in the offset prior. Magnitude uncertainties are from the blank-aperture noise (Section~\ref{sec:imaging}).
}
\label{tab:path_candidates}
\begin{tabular}{ccccccccc}
\toprule
RA (J2000) & Dec (J2000) & $\phi$ & $m_{\rm F200W,AB}$ & $m_{\rm F322W2,AB}$ & Separation & $P(O_i)$ & $p(x|O_i)$ & $P(O_i|x)$ \\
Degrees & Degrees & arcsec & mag & mag & arcsec & & arcsec$^{-2}$ & \\
\midrule
350.79347 & -30.40541 & 0.123 & $29.60\pm0.40$ & $29.16\pm0.25$ & 0.25 & 0.107 & 1.1 & 0.987 \\
350.79377 & -30.40516 & 0.099 & $28.92\pm0.22$ & $28.47\pm0.13$ & 1.53 & 0.151 & $2.1\times10^{-5}$ & $2.5\times10^{-5}$ \\
350.79411 & -30.40534 & 0.086 & $30.07\pm0.62$ & $29.32\pm0.29$ & 2.21 & 0.085 & $8.9\times10^{-11}$ & $6.1\times10^{-11}$ \\
350.79285 & -30.40504 & 0.103 & $29.27\pm0.30$ & $28.92\pm0.20$ & 2.32 & 0.126 & $9.1\times10^{-12}$ & $9.3\times10^{-12}$ \\
350.79271 & -30.40510 & 0.094 & $29.10\pm0.26$ & $28.45\pm0.13$ & 2.54 & 0.138 & $3.4\times10^{-14}$ & $3.8\times10^{-14}$ \\
350.79258 & -30.40575 & 0.117 & $28.33\pm0.12$ & $28.33\pm0.12$ & 2.80 & 0.203 & $2.6\times10^{-15}$ & $4.3\times10^{-15}$ \\
350.79246 & -30.40555 & 0.023\rlap{\tablenotemark{a}} & $29.06\pm0.25$ & $29.46\pm0.33$ & 2.98 & 0.140 & $1.2\times10^{-20}$ & $1.4\times10^{-20}$ \\
\bottomrule
\end{tabular}
\tablenotetext{a}{For this source the enclosed flux decreases beyond a radius of $\approx0\farcs2$, so its
  \texttt{FLUX\_RADIUS} (normalized to the Kron flux) is unreliable. Adopting $\phi=0\farcs1$  leaves $P(O|x)$ for \host\
  unchanged.}
\end{table*}

\subsection{Host galaxy spectroscopy}
\label{sec:spec}

JWST/NIRSpec fixed-slit spectroscopy of \host\ 
was obtained on 2025 June 22 under GO-5743, using the S200A1 slit with the G140M grating and F100LP filter. The observations used a five-point nod pattern and the NRSIRS2 readout pattern, giving a total effective integration time of 9118\,s. 
This configuration was chosen to cover H$\alpha$ over $0.48<z<1.87$, which approximately spans the 3$\sigma$ uncertainty on the FRB redshift of $0.36<z<1.88$ given its radio properties and non-detections of the host in ground-based imaging (given by $P(z|U,{\mathbf x}_{\rm rad})$, as described in Section~\ref{sec:redshift} below).

\begin{figure*}
\centering
  \includegraphics[trim=0cm 0.0cm 0cm 0.0cm, clip=true,  scale=.6]{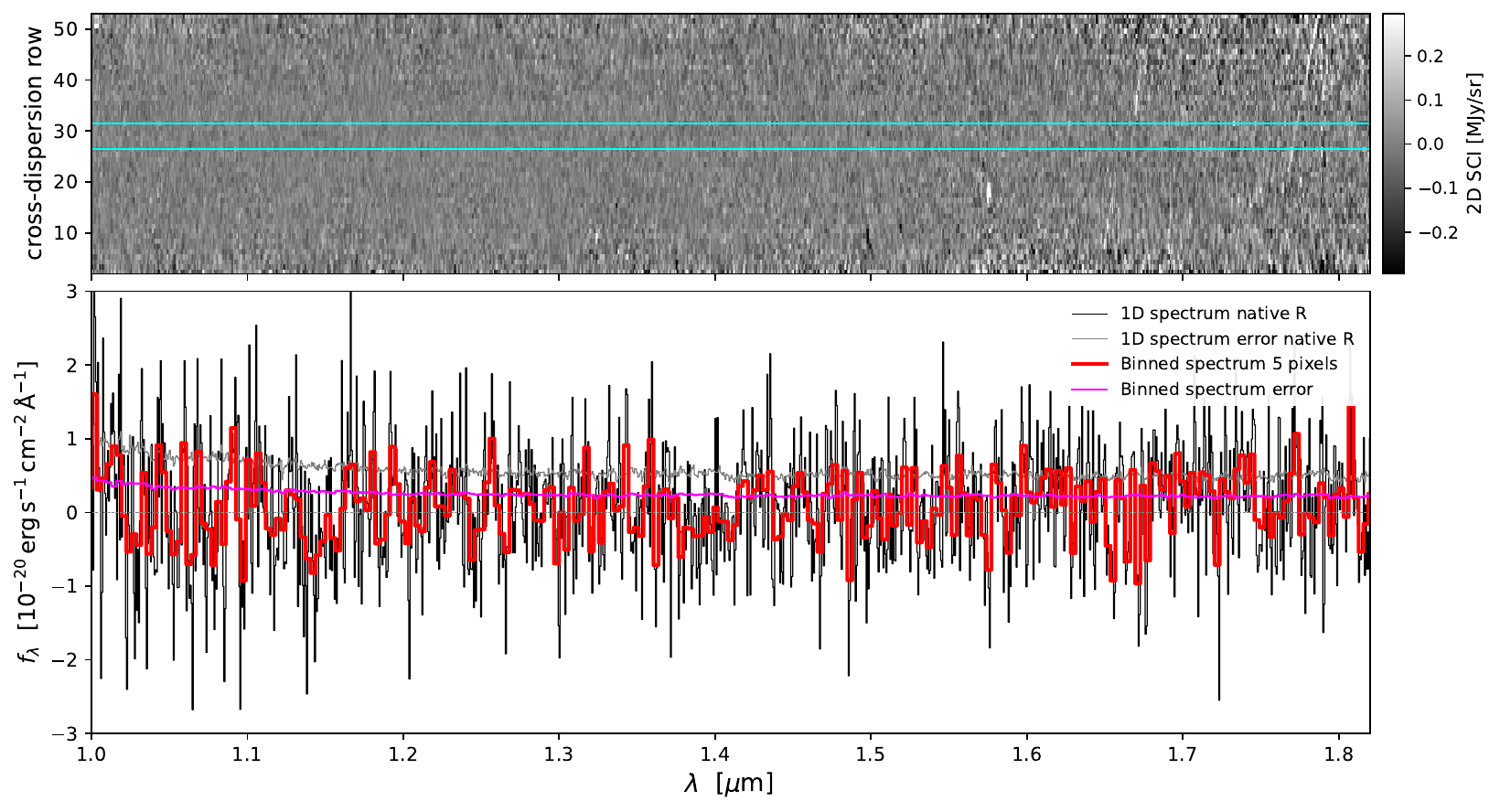}
  \caption{JWST/NIRSpec spectrum of the \frbb\ host candidate. 
The upper panel shows the rectified two-dimensional S200A1 spectrum, with the cyan box marking the extraction aperture used for the one-dimensional spectrum.
The lower panel shows the extracted one-dimensional spectrum at the native spectral sampling in black, with the corresponding $1\sigma$ uncertainty shown in gray. 
The red curve shows the spectrum binned by five native pixels, with the binned uncertainty shown in magenta. 
  \label{fig:spec}}
\end{figure*}

The NIRSpec data were reduced with the JWST Calibration Pipeline \texttt{v2.0.0}, using CRDS context \texttt{jwst\_1535.pmap}. The final calibrated two-dimensional spectrum is shown in Figure~\ref{fig:spec}. No emission-line features (or continuum) are detected in either the rectified two-dimensional spectrum or the extracted one-dimensional spectrum.

We performed several additional reductions to test whether the non-detection could be driven by the nodding/background-subtraction strategy. These included jackknife reductions and reductions using independent subsets of the nod positions, including the larger-offset nod combinations 1,3,5 and 2,4, to check for possible self-subtraction of compact emission. None of these tests revealed a visible emission line in the two-dimensional spectrum. As an independent check, we also reduced the data with \texttt{msaexp}\footnote{https://msaexp.readthedocs.io} \citep{Brammer2023}, which applies custom NIRSpec calibrations and allows the usable G140M/F100LP wavelength coverage to be extended beyond the nominal pipeline cutoff. Although this places the relevant traces on the NRS2 detector where the noise is higher, the independent reduction likewise shows no visible emission-line detection. We rule out any lines exceeding a $3\sigma$ detection level of $\sim3\times10^{-19}$ erg  cm$^{-2}$ s$^{-1}$ anywhere in the band (the sensitivity varies by $\sim$20\% across the band, being slightly more sensitive in the central region of the band where H$\alpha$ would appear at the most probable redshift range). In the vicinity of the cosmic-clock-predicted redshift of $z =1.330 \pm 0.015$, the most significant feature is a positive excursion at 1.5282 $\mu$m ($z_{\mathrm H\alpha} = 1.328$), which persisted across all alternative reduction approaches with a significance of 2--2.5$\sigma$. However, accounting for the number of independent spectral elements searched, a 2$\sigma$ feature is fully consistent with noise (false-alarm probability $\sim$0.47 even within the narrow redshift prior window).

\section{Results and Discussion} \label{sec:results}

\subsection{The likely redshift of \host}
\label{sec:redshift}

\begin{figure}
    \centering
    \includegraphics[width=\linewidth]{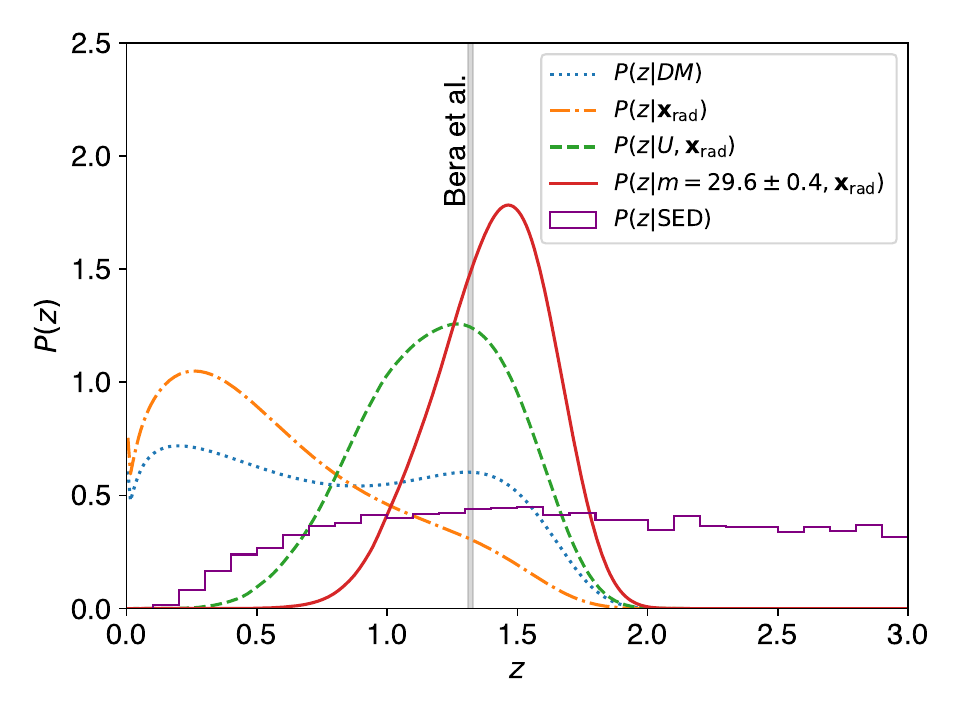}
    \caption{Redshift estimates for \frbb\ based 1) purely on its DM, blue dotted; 2) also including its other radio properties (S/N, width, and the primary beam attenuation), orange dash-dot; 3) further including the upper limits from the VLT/FORS2 images, green dashed; 4) also including the host's $m_{\rm F200W,AB}=29.6 \pm 0.4$ from JWST, red solid; and 5) predictions from SED fitting of \host\ only, purple histogram. The cosmic clock prediction from \citet{Bera24} is shown as a gray vertical bar.}
    \label{fig:pz}
\end{figure}

% prospector modeling
To derive a photometric redshift and host stellar population properties, we model the JWST photometry and Very Large Telescope (VLT) photometric limits with the stellar population synthesis framework \texttt{Prospector} \citep{Johnson+21}. 
We assume a non-parametric star formation history, utilizing a continuity prior across eight age bins
\citep{Leja_etal_2020}, the \citet{Gallazzi2005} mass-metallicity relation, \citet{Kroupa01} initial mass function, \citet{KriekandConroy13} dust attenuation curve, nebular line emission, and a pixel outlier model to marginalize over poorly modeled noise. We use the stellar population synthesis library \texttt{python-fsps} to generate the model spectral energy distributions (SEDs) \citep{Conroy2009, Conroy2010} and sample from the posteriors with the dynamic nested sampling routine \texttt{dynesty} \citep{Speagle2020}. We first allow the redshift to vary over a broad uniform prior of $z=(0.1, 3.0)$ in order to establish what constraints can be placed on the host redshift by the photometry alone. The resulting photometric redshift is $z=1.64^{+0.90}_{-0.81}$ (median and 68\% credible interval), but the posterior (purple histogram in Figure~\ref{fig:pz}) is almost flat above $z\sim0.8$ and remains substantial at the upper bound of the prior, so this range is largely set by the prior. With only two photometric detections, the SED therefore excludes very low redshifts but does not otherwise usefully constrain the redshift. The properties of the FRB itself provide a much stronger constraint.

The redshift distribution implied purely by the DM of \frbb, $P(z|{\rm DM})$, is shown as the blue dotted line in Figure~\ref{fig:pz}. This prediction is made using the {\sc zDM} code \citep{zdm_methods} --- this is performed identically to the original work of \citet{Marnoch2023}, but with updated FRB population parameters from \citet{2026arXiv260927282H}. Based solely on the FRB DM, the FRB is somewhat more likely to originate at low ($z<1$) redshift with a large excess DM than it is to lie near the Macquart relation at $z \sim 1.3$.
We can then incorporate the specific radio-detected properties of \frbb, namely its position in the detection beam, total observed width, and S/N (collectively, $\mathbf{x}_{\rm rad}$). Influenced by the high S/N of 31.7, the probability distribution $P(z|\mathbf{x}_{\rm rad})$ shifts toward lower redshifts, as shown in the orange dash-dotted line.

The `Marnoch23' model of FRB host galaxy magnitudes predicts the $P(m_r|z)$ distribution of FRB hosts \citep{LSSTFRBs}. 
It is based on the jointly modeled photometry and spectroscopy of FRB host galaxies by     \citet{2023ApJ...954...80G}, and the implied redshift-dependence of their r-band magnitudes derived by
     \citet{Marnoch2023}.
 Combined with the estimated completeness of VLT/FORS2 images by \citet{ClancyPATH}, and the redshift dependence $P(z|{\mathbf x}_{\rm rad})$ from {\sc zDM}, the probability distribution of redshifts given both that the true host is unseen in VLT/FORS2 images, $P(z|U,{\mathbf x}_{\rm rad})$ (green dashed line), and given the host magnitude (and its uncertainty) from the JWST F200W imaging, $P(z|m=29.6 \pm 0.4,{\mathbf x}_{\rm rad})$ (red solid line), are also shown. In contrast to expectations based on ${\mathbf x}_{\rm rad}$ alone, these predict a high redshift for \frbb, with the latter giving a 68\% credible range of $z=1.41_{-0.25}^{+0.21}$. Note that we have approximated the FRB $r$-band magnitude distribution to apply to the JWST NIRCam F200W magnitude. Furthermore, the Marnoch23 model is based on FRB hosts with $z < 0.6$, which also limits its accuracy in the $z>1$ range considered here. Nonetheless, when applied to FRB\,20240304B discovered by MeerKAT at $z=2.148$ \citep{Caleb26}, the model predicts a host galaxy magnitude of $m_R=27.1_{-2.8}^{+2.3}$, which is consistent with the observed host magnitudes of $m_{\rm F200W}=27.8$ and $m_{\rm F322W2}=28.7$.

We therefore adopt $P(z|m,{\mathbf x}_{\rm rad})$ as our best estimate of the redshift of \host. Its central 99\% interval is $0.78<z<1.88$, which we use to inform further analysis of the host galaxy below. 
%The upper end of this range is set almost entirely by the DM, since beyond $z\approx2$ even a minimal contribution from the intergalactic medium would exceed the observed value: the equivalent upper bound from $P(z|{\rm DM})$ alone is $z<1.80$. 
The cosmic clock prediction of $z=1.330\pm0.015$ lies well within this range.

\subsection{Host galaxy properties}
\label{sec:properties}

\begin{figure*}
    \centering
    \includegraphics[width=0.9\textwidth]{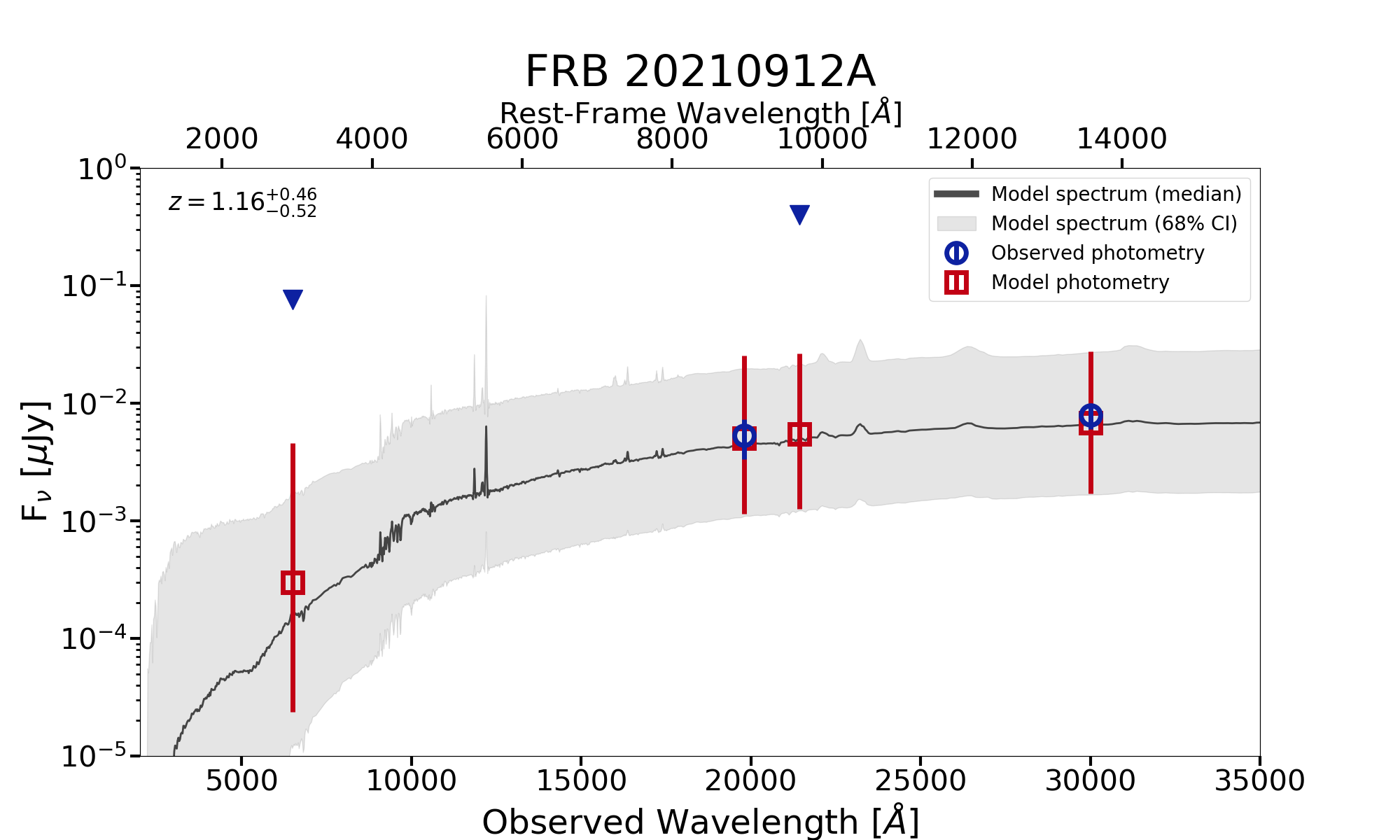}
    \caption{The spectral energy distribution (SED) of \host\ using photometry from the JWST observations reported here (blue circles) and upper limits from the VLT observations (blue triangles) reported by \citet{Marnoch2023}. The median \texttt{Prospector} model spectrum and its 68\% credible interval are shown in gray, and the corresponding model photometry as red squares. The model is that used to derive the host properties, with a uniform redshift prior of $0.1<z<1.875$; the annotated redshift is the median of the resulting posterior and is strongly influenced by this prior.}
    \label{fig:SED}
\end{figure*}

To derive the stellar population properties of \host, we repeat the \texttt{Prospector} modeling with the redshift prior restricted to the range allowed by the properties of the FRB. We use a uniform prior over $0.1<z<1.875$, where the upper bound is the 99.5th percentile of $P(z|m,{\mathbf x}_{\rm rad})$. We impose only this bound, rather than using the full $P(z|m,{\mathbf x}_{\rm rad})$ as a prior, because the latter already makes use of the F200W magnitude. With two photometric detections the results inevitably depend on the adopted priors, but they are not sensitive to the choice of upper bound: raising it to $z=3$ increases the median stellar mass by only 0.2\,dex.

The host is best described as a low-mass dwarf galaxy, with a (surviving) stellar mass of log(M$_*$/M$_{\odot}) = 7.24^{+0.38}_{-0.51}$ and a mass-weighted age of $t_{\rm m} = 2.38^{+0.71}_{-1.00}$ Gyr (values denoting the median and 68\% credible interval). We present the SED in Figure~\ref{fig:SED}.

The star formation rate (SFR, averaged over the last 100 Myr) is poorly constrained, with a posterior median and 68\% credible interval of $0.004^{+0.013}_{-0.003}$~M$_{\odot}$ yr$^{-1}$, and a 99.7\% upper limit of 0.134 M$_{\odot}$ yr$^{-1}$. Calculating the specific star formation rate (sSFR = SFR/M$_{*}$) for each posterior draw gives $\log({\rm sSFR/yr^{-1}}) = -9.6^{+0.6}_{-0.9}$, with a 99.7\% upper limit of $-8.3$.  
The threshold for star-forming galaxies under the \citet{Tacchella+22} mass-doubling criterion lies in the range $-10.3 < \log({\rm sSFR/yr^{-1}}) < -10.0$ across the redshift range $0.78 < z < 1.88$, meaning that our results permit (but do not require) an actively star-forming galaxy.
The SED-based SFR limit is consistent with that obtained using the 3$\sigma$ upper limit on H$\alpha$ presented in Section~\ref{sec:spec} and the \citet{KennicuttEvans12} H$\alpha$ luminosity--SFR relation, which yields $\leq0.005-0.04$~M$_{\odot}$ yr$^{-1}$ (uncorrected for dust attenuation) for $0.78<z<1.88$.

Since, at a fixed luminosity, the oldest possible stellar population at a given redshift has the highest mass-to-light ratio, the NIRCam photometry can also be used to place a robust upper limit on the stellar mass of \host\ that is independent of SED modeling.
Modeling \host\ as a dust-free simple stellar population formed at $z_{\rm form}=10$ (using \texttt{FSPS}, \citealt{Conroy2009,Conroy2010}, with a \citealt{Kroupa01} initial
mass function and metallicities in the range $-1\le\log(Z/Z_\odot)\le0.2$) and scaling the
model to the observed flux in either F200W or F322W2 (which give nearly identical limits), we find $\log(M_*/M_\odot)<7.7$ at $z=1.33$ and $<7.9$ at $z=1.7$. These limits change by $\lesssim0.1$\,dex for modest
dust attenuation ($A_V\approx0.3$), and are consistent with the SED-derived mass.

% comparison to field galaxies
To place \frbb's host in the context of field galaxies at similar redshifts, we compare to the COSMOS sample \citep{Laigle_etal_2016} with stellar population properties derived using \texttt{Prospector} \citep{Leja_etal_2020}. While COSMOS is not complete at the mass of \frbb's host, there are field galaxies with similarly low SFRs. And in terms of sSFR, the central 68\% of the COSMOS sample sSFRs at $0.8\leq z \leq 1.9$ is $\log({\rm sSFR/yr^{-1}}) = -9.2^{+0.4}_{-0.5}$, which overlaps the 68\% credible interval for the \frbb\ host. It is difficult to fully contextualize the prevalence of \frbb-like galaxies with available data, but ongoing and future JWST galaxy surveys will give better constraints on the mass and luminosity functions of such faint galaxies at these redshifts.

\subsection{Implications for FRB host galaxies}

% comparison to other hosts 
The $z\gtrsim1$ FRB host landscape is very sparsely populated, but two hosts have sufficient data to draw comparisons against. Firstly, FRB\,20220610A at $z=1.017$ was discovered by ASKAP \citep{Ryder23} and localized to a compact group of galaxies \citep{Gordon+24}. Its host galaxy within the group is much more massive (log(M$_*$/M$_{\odot}) = 9.69$) and star forming (SFR = 1.67 M$_{\odot}$\,yr$^{-1}$) than \frbb's host, and has a luminosity of $\sim10^{9}~L_{\odot}$. Secondly, FRB\,20240304B discovered by MeerKAT was localized to its host galaxy at $z=2.148$ \citep{Caleb26}. While the stellar mass of the FRB\,20240304B host galaxy is similar to (or slightly lower than) \frbb's host, its SED-derived star formation rate  averaged over the last 100\,Myr (0.09 M$_{\odot}$\,yr$^{-1}$) is $>$20 times our median value, although it lies below our 99.7\% upper limit.
The luminosity of FRB\,20240304B's host is also much higher at $\approx2\times10^{9}~L_{\odot}$, and it shows strong H$\alpha$ and [O\,{\sc iii}]$\lambda5007$
emission, with an H$\alpha$+[N\,{\sc ii}] flux of $4.2\times10^{-18}$\,erg\,cm$^{-2}$\,s$^{-1}$
\citep{Caleb26}. This corresponds to $L({\rm H}\alpha)\approx1.5\times10^{41}$\,erg\,s$^{-1}$, $\gtrsim20$ times greater than the $3\sigma$ limit for the \frbb\ host, despite the similar stellar mass.
The H$\alpha$ luminosity of the FRB\,20240304B host implies an SFR of $\approx0.8$\,M$_\odot$\,yr$^{-1}$ \citep{KennicuttEvans12}, roughly nine times its 100\,Myr-averaged SED value and consistent with a bursty and young stellar population \citep[$\sim$90\% of its stellar mass formed within the last 30\,Myr;][]{Caleb26}. The H$\alpha$ limit for \frbb's host therefore provides a starker   contrast in recent star formation between these two FRB host galaxies than the SED modeling does.
\frbb's host is consistent with a tendency for $z\gtrsim1$ FRBs to originate in low-mass galaxies but considerably extends the minimum luminosity and star formation rate: within the 99\% credible redshift range of $0.78<z<1.88$ (Figure~\ref{fig:pz}), \frbb's host ranges from $\nu L_\nu\sim 0.6-5\times10^{7}~L_{\odot}$ in the F200W filter. This means it is likely the least luminous host  galaxy for any FRB known at this time (see, e.g., \citealt{2024ApJ...977L...4H}) despite recent efforts to uncover non-repeaters in dwarf host galaxies \citep{Dong2026}. In any case, it is certainly the least luminous host galaxy for an apparently non-repeating FRB; excluding repeating sources, the current lowest-luminosity host is $1.6\times10^8~L_{\odot}$ for FRB 20230708A \citep{Muller26}.
In the small sample of $z>1$ FRB host galaxies uncovered to date, no quiescent or transitioning galaxy has yet been confirmed (in contrast to lower redshifts where a few such exemplars are seen; e.g., \citealp{2023ApJ...954...80G,DSA_Sharma_sfr,Connor23,Eftekhari+25,Gordon+25}); whether this is a function of the small number statistics, the reduced prevalence of such galaxies generally at higher redshift, or a reflection on the FRB population itself awaits further expansion of the sample size.

\section{Conclusion}

Using JWST/NIRCam observations, we have detected the host galaxy of \frbb, which had eluded detection with deep ground-based imaging. The host is the faintest-yet known FRB host, being an $m_{\mathrm{F200W,AB}}=29.60 \pm 0.40$ dwarf galaxy. Spectroscopic observations with JWST/NIRSpec find no significant emission lines, meaning we are unable to confidently constrain the spectroscopic redshift of the host galaxy. The plausible redshift range based on burst properties and host galaxy magnitude is $z=1.41_{-0.25}^{+0.21}$, which remains consistent with the ``cosmic clock" prediction of $z=1.33$ made by \citet{Bera24}. 
These redshift constraints, coupled with the NIRCam photometry, likely make \frbb's host the least-luminous FRB host galaxy (and close to the least massive) identified to date.
This update to the limits of the FRB host galaxy distribution is particularly valuable to
models associating FRBs to potential progenitors via their host galaxy properties and searching for any redshift dependence in FRB hosts.
At the same time, the quest to identify the host of \frbb\ (and the difficulty in measuring its spectroscopic redshift) provides a sobering view of the challenges that will be faced by future FRB surveys that will probe a larger number of more-distant FRBs, with potentially even fainter host galaxies.

%% Please use the acknowledgment and contribution environments. This will 
%% be anonomyized when the "anonymous" style option is used. 
\begin{acknowledgments}
This  work uses data obtained from Inyarrimanha Ilgari Bundara / the CSIRO Murchison Radio-astronomy Observatory. We acknowledge the Wajarri Yamaji People as the Traditional Owners and native title holders of the Observatory site. CSIRO’s ASKAP radio telescope is part of the Australia Telescope National Facility (https://ror.org/05qajvd42). Operation of ASKAP is funded by the Australian Government with support from the National Collaborative Research Infrastructure Strategy. ASKAP uses the resources of the Pawsey Supercomputing Research Centre. Establishment of ASKAP, Inyarrimanha Ilgari Bundara, the CSIRO Murchison Radio-astronomy Observatory and the Pawsey Supercomputing Research Centre are initiatives of the Australian Government, with support from the Government of Western Australia and the Science and Industry Endowment Fund.

Part of this work was performed on the OzSTAR national facility at Swinburne University of Technology. The OzSTAR program receives funding in part from the Astronomy National Collaborative Research Infrastructure Strategy (NCRIS) allocation provided by the Australian Government, and from the Victorian Higher Education State Investment Fund (VHESIF) provided by the Victorian Government.

This work is based on observations made with the NASA/ESA/CSA James Webb Space Telescope. The data were obtained from the Mikulski Archive for Space Telescopes at the Space Telescope Science Institute, which is operated by the Association of Universities for Research in Astronomy, Inc., under NASA contract NAS 5-03127 for JWST. These observations are associated with program \#GO-5743. The specific observations analyzed can be accessed via \dataset[https://doi.org/10.17909/h1mw-jz46]{https://doi.org/10.17909/h1mw-jz46}. Support for US investigators in program \#GO-5743 was provided by NASA through a grant from the Space Telescope Science Institute,
which is operated by the Association of Universities for Research in Astronomy, Inc., under NASA contract NAS 5-03127.

The National Radio Astronomy Observatory and Green Bank Observatory are facilities of the U.S. National Science Foundation operated under cooperative agreement by Associated Universities, Inc.

KG and TN acknowledge support from Australian Research Council Laureate Fellowship FL180100060.

MG and CWJ acknowledge support from the Australian Government through the Australian Research Council Discovery Project DP210102103. ATD, RMS, and YW acknowledge support through Australian Research Council Discovery Project DP220102305. ATD and RMS acknowledge support from Australian Research Council Centre of Excellence for Gravitational Wave Discovery (OzGrav), through project number CE230100016.

ACG and WF acknowledge support by National Science Foundation under grant No. AST-2206494 as members of the Fast and Fortunate for FRB Follow-up team. ACG acknowledges support by The Brinson Foundation through a Brinson Prize Fellowship grant. WF further acknowledges support by National Science Foundation under grant Nos. AST-2308182, AST-2432037, and CAREER grant No. AST-2047919, the David and Lucile Packard Foundation and the Research Corporation for Science Advancement through Cottrell Scholar Award \#28284. 

This work made use of OpenAI's ChatGPT and Anthropic's Claude (including Claude Code and the Opus and Fable models) to review analysis code, undertake independent cross-checks of the data reduction and derived quantities presented in this paper, and to check the manuscript contents and grammar/spelling for internal consistency. Suggested edits or additions to the text as a result of these checks were reviewed and/or modified by the authors prior to incorporation.

\end{acknowledgments}

\begin{contribution}
%%This section gives authors the space to recognize author contributions. The text inside this environment is NOT counted towards the total word quanta. At a minimum, manuscripts are expected to include this text:

ATD led the JWST proposal and coordinated the manuscript.
ATD, AJ, MG, and AB undertook the FRB positional analysis.
TN, KG, and ATD planned the JWST observations.
LK and TN led the NIRCam reduction.
TN led the NIRSpec reduction.
LAK and JXP led the PATH analysis.
ACG led the Prospector analysis.
CWJ and JLH led the zDM inference.
All authors contributed to editing and improving the manuscript.

\end{contribution}

\facilities{JWST, ASKAP, VLA}

\software{
 astropy \citep{2013A&A...558A..33A,2018AJ....156..123A,2022ApJ...935..167A},
 CASA \citep{2022PASP..134k4501C},
dynesty \citep{Speagle2020}, 
prospector \citep{Johnson+21},
python-fsps \citep{Conroy2009, Conroy2010},
 JWST Calibration Pipeline \citep{Bushouse2026},
 Photutils \citep{Bradley2025},
 msaexp \citep{Brammer2023},
 grizli \citep{Grizli},
 SEP \citep{Barbary2016},
 astropath \citep{Aggarwal21},
 zDM \citep{zdm_methods}
}


\bibliography{jwst}{}
\bibliographystyle{aasjournalv7}



\end{document}